\documentclass[preprint,superscriptaddress,aps,longbibliography]{revtex4-2}
\usepackage[utf8]{inputenc}
\usepackage[T1]{fontenc}
\usepackage{amsmath}
\usepackage{amssymb}
\usepackage{graphicx}
\usepackage[capitalize, nameinlink]{cleveref}
\usepackage{subfigure}
\graphicspath{{figures/}}
\usepackage{adjustbox}
\usepackage{booktabs}
\usepackage{multirow}

\usepackage{color}
\usepackage{rotating}
\usepackage{ulem}
\usepackage{soul}
\usepackage{placeins}

\begin{document}

\title{Self-Induced Tunable Microwave Floquet Frequency Comb in a Raised Vertex-Modified Artificial Spin Ice}

\author{N. Rentzber}
\affiliation{Center for Magnetism and Magnetic Nanostructures, University of Colorado Colorado Springs, Colorado Springs, CO, USA}
\author{E. Iacocca}
\email{eiacocca@uccs.edu}
\affiliation{Center for Magnetism and Magnetic Nanostructures, University of Colorado Colorado Springs, Colorado Springs, CO, USA}

\begin{abstract}
Artificial spin ices (ASIs) are geometric arrays of nanomagnets that provide a versatile platform for controlling spin-wave dynamics through geometry, frustration, and dipolar coupling. However, the weak dynamic dipolar coupling between nanomagnets has hindered their progress as magnonic crystals. Here, we propose a square ASI geometry featuring cylindrical vertex modifiers raised above the nanomagnets to enhance the dynamic dipolar coupling. Through numerical simulations, we have found that nonlinear dynamics occur, exemplified by a self-Floquet frequency comb driven by a single harmonic microwave field. The comb exists in a range of applied field magnitudes, frequencies, and angles relative to the ASI. The comb spacing is found in the $300$~MHz range, and is due to the dynamic coupling between the modes and a whispering gallery mode excited in the cylindrical vertex modifiers. Our work opens a new avenue to utilise ASIs for microwave electronics and signal processing.
\end{abstract}
\maketitle
\newpage

Floquet engineering allows for the time-modulation of a system's Hamiltonian, unlocking a wealth of interesting phenomena in a variety of systems~\cite{Oka2019,Rudner2020}. Floquet topological insulators have been found in photonics~\cite{Rechtsman2013} and semiconductors~\cite{Lindner2011,Nagulu2022,Chassot2026,Pareek2026}, and Floquet states have been found in graphene~\cite{Merboldt2025}, quantum entangled systems~\cite{Ji2026}, and time crystals~\cite{Else2016}. In magnetic materials, Floquet engineering has been difficult to achieve because the Hamiltonian is dominated by the large exchange interaction which competes with the external field drive. In turn, several studies have focused on self-induced Floquet engineering, i.e., taking advantage of internal modes to drive a time-dependent modification of the effective field resulting in frequency combs. This has been shown for interactions between magnons and nonlinear textures~\cite{Wang2021,Heins2026,Seeger2026,Heins2026b,Liu2026}, nonlinear interactions in synthetic antiferromagnets~\cite{Ferona2019,Wood2026,Devolder2026}, inelastic scattering~\cite{Bai2025}, three-magnon scattering~\cite{Hula2022,Guo2026}, and four-magnon scattering~\cite{Yan2026}. However, it has recently been shown that frequency combs also appear under an external field drive in an unlikely magnetic system: a macroscopic artificial spin ice~\cite{Peroor2025}. This raises natural questions about whether such an effect can be observed in nanomagnetic systems with practical applications and what has been the main deterrent to achieving nonlinear dynamics in nanomagnetic systems.

Artificial spin ices (ASIs)~\cite{Skjaervo2020,Sultana2025} are geometric arrangements of nanomagnets that have been investigated from the point of view of magnonics for about a decade~\cite{Gliga2013,Iacocca2016,Jungfleisch2016,Arroo2019,Gliga2020,Iacocca2020,Lendinez2021,Gartside2021,Vanstone2022}, leveraging their reconfigurability by external fields. This reconfigurability has been prominently displayed by the use of ASIs in reservoir computing~\cite{Gartside2022,Stenning2024,Lee2024}, where the nonlinear behaviour originates from the magnetisation states rather than the GHz excitations, i.e., from spin waves. In the spirit of self-induced Floquet engineering, nonlinear phenomena are necessary. Recently, parametric pumping has been achieved in ASIs~\cite{Lendinez2023} and vortex dynamics have been excited in a trilayer-based ASI~\cite{Dion2024}, both examples of nonlinear responses. However, none of these experiments have shown frequency combs. Here, we show that self-induced Floquet frequency combs can be excited in an ASI decorated with vertically raised vertex modifiers~\cite{Ostman2018} that overlap with the ASI to enhance the dynamic coupling.

The key finding of our work is the use of geometry to enhance the dynamic coupling in ASIs and unlock nonlinear dynamics. This resolves the long-standing problem of weak dynamic coupling in which only ferromagnetic resonance could be excited. Because of the nonlinear coupling and its concomitant spectral mixing, we excite and sustain a frequency comb by an externally applied microwave field. In contrast to other mechanisms, we rely on parametric pumping of nonlinear modes in the ASI, coupled to a whispering gallery mode~\cite{Schultheiss2019} excited in the vertex modifiers. This implies that the comb-tooth spacing is determined by both the external field, through the nonlinear coupling between amplitude and frequency, and the geometry of the vertex modifier, through the resonant frequency of the whispering gallery mode. The presented geometry is feasible to realise experimentally and opens new opportunities for ASIs as magnonic crystals as well as the excitation of nonlinear phenomena towards their application as reconfigurable microwave devices.

\section*{Frequency Comb in Raised Vertex-Modified ASI}
\label{sec:geometry}

\begin{figure}[t]
\centering
\includegraphics[width=5.8in]{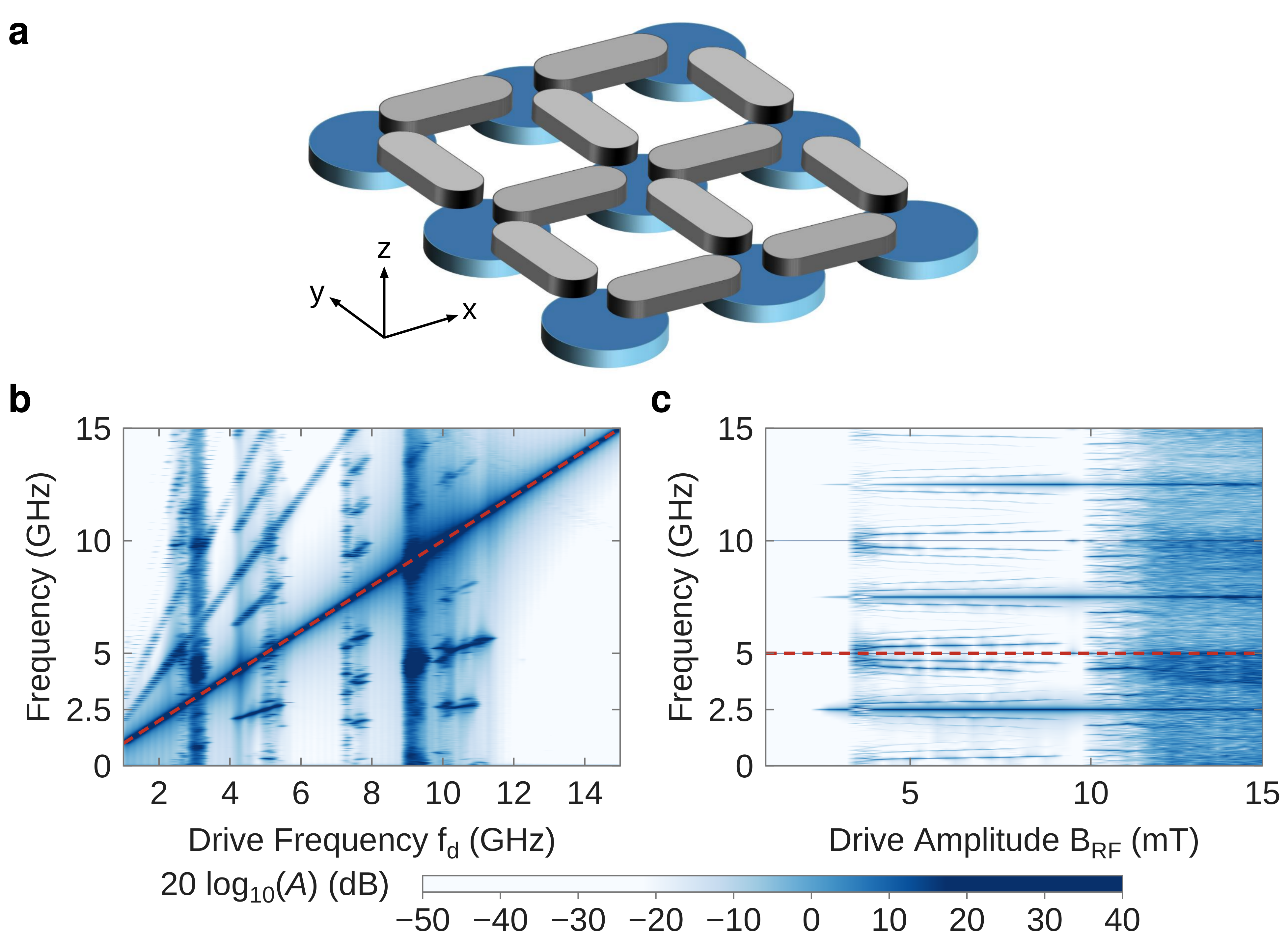}
\caption{\textbf{Dynamic Response of a Raised Vertex-Modified ASI.} \textbf{a} Schematic illustration of the raised vertex-modified square ASI. The nanomagnets are illustrated by grey stadium-shaped elements. The vertex modifiers illustrated by blue cylinders are placed over the ASI vertex locations. \textbf{b} Frequency response as a function of the drive frequency, $f_d$, and $B_\mathrm{RF}=5$~mT. The harmonic drive frequency is shown by a red dashed line. Nonlinear effects are seen in the excitation of integer and fractional harmonics as well as the increased spectral content in the vicinity of 5.0~GHz, 7.7~GHz, and 9.2~GHz. \textbf{c} Frequency response as a function of the drive field amplitude, $B_\mathrm{RF}$, and $f_d=5$~GHz. The harmonic drive frequency is shown by a red dashed line. An onset of nonlinear dynamics is observed at 3.5~mT, with a spectrum composed of a fundamental peak at half the drive frequency and equidistant peaks relative to each harmonic. At 10~mT, a second transition marks the onset of incoherent dynamics, evidenced by the broad spectral content. }
\label{fig:geometry}
\end{figure}

The raised vertex-modified ASI is schematically illustrated in Fig.~\ref{fig:geometry}\textbf{a}. The square ASI shown by grey elements is composed of stadium-shaped nanomagnets that are 200~nm long, 60~nm wide, and 10~nm thick. The raised cylindrical vertex modifiers shown by blue elements have a diameter $D$ and a thickness of 10~nm and are raised by a 5~nm nonmagnetic spacer. {The small vertical offset maximises the dipolar coupling between the modifiers and the square ice. This approach contrasts with previous proposals~\cite{Ostman2018} in which a planar structure limited the magnet proximity to the accuracy of the patterning method, typically on the order of 40~nm. This difference is important because the dipole field scales with the inverse cubic distance. We perform micromagnetic simulations, detailed in the Methods, to optimise the modifier's diameter. As detailed in the Supplementary Material~\ref{SI1}, we estimate that an overlap of approximately the nanomagnet's width provides sufficient coupling, resulting in a diameter of $D=120$~nm. This overlap provides coupling between the vertex modifiers and the nanomagnets' edges, which are the main source of dynamic dipole fields~\cite{Heyderman2013}.}

To drive nonlinear magnetisation dynamics in the GHz domain, a uniform radio-frequency (RF) field is applied onto the square ASI
\begin{equation}
	\label{eq:angle}
	\mathbf{B}_{\mathrm{RF}}(t)=B_{\mathrm{RF}}\sin(2\pi f_{\mathrm{d}}t)(\cos\theta_i\,\hat{\mathbf{x}}+\sin\theta_i\,\hat{\mathbf{y}}),
\end{equation}
consisting of amplitude ($B_{\mathrm{RF}}$), drive frequency ($f_{\mathrm{d}}$), and angle of incidence ($\theta_i\,$). The ASI is stabilised in a remanent state as an initial condition. We first investigate the frequency response under a field magnitude of $B_\mathrm{{RF}}=5$~mT and $\theta_i\,=0^\circ$, corresponding to the applied field being driven along the $x$-axis. The details are described in the Methods. The spectral response of the averaged out-of-plane magnetisation are shown in Fig.~\ref{fig:geometry}\textbf{b}. Several features in the spectrum suggest the increased dynamic coupling resulting in nonlinearity. Similar to Ref.~\cite{Lendinez2023}, higher-order and half-harmonics are observed and an increased spectral content develops between several frequency ranges. In particular, we see an increased spectral content exhibiting discrete and sharp features in the vicinity of 5.0~GHz, 7.7~GHz, and 9.2~GHz.

To unambiguously determine if this increased spectral content is related to the onset of nonlinear dynamics, we set $f_\mathrm{d}=5$~GHz and sweep the magnetic field amplitude, with details reported in the Methods. The spectra for the averaged out-of-plane magnetisation are shown in Fig.~\ref{fig:geometry}\textbf{c}. Direct excitation is observed at low field magnitudes, with evidence of higher-order harmonics (weak nonlinearities) that are typical of magnetisation dynamics. At 3.5~mT, a sudden transition occurs, and the spectral content increases by displaying equidistant peaks and a fundamental peak at half the drive frequency, $2.5$~GHz. As we show below, this regime exhibits a self-induced Floquet frequency comb. This sudden transition is also a signature of nonlinear dynamics and is reminiscent of the transition seen in Ref.~\cite{Peroor2025}. At 10~mT, the system undergoes a second transition in which the spectral content exhibits a pronounced background, indicating incoherent dynamics.

\begin{figure}[t]
\centering
\includegraphics[width=5.5in]{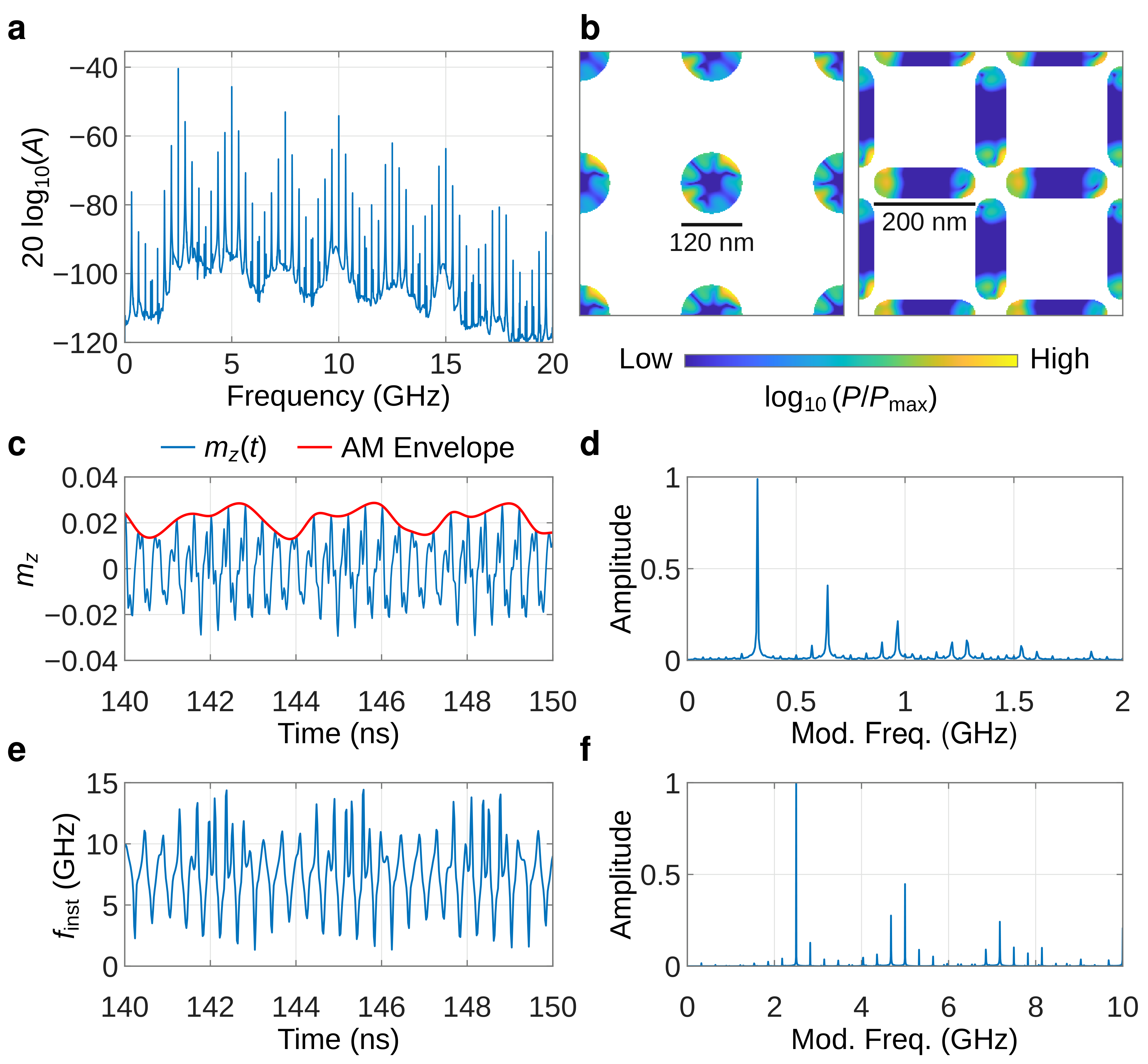}
\caption{\textbf{Properties of Self-Induced Floquet Frequency Comb.} \textbf{a} Spectrum of the mean average out-of-plane magnetisation $m_z(t)$ for the selected 5~GHz, 5~mT drive, exhibiting a frequency comb. \textbf{b} Whispering gallery mode at $321$~MHz in the cylindrical vertex modifiers and edge mode profile of the nanomagnets. \textbf{c} Section of the out-of-plane magnetisation time-trace, where its envelope is highlighted by a red curve. This amplitude modulation is nonlinear. \textbf{d} Normalised spectrum of the amplitude modulation, showing a fundamental at $321$~MHz and higher harmonics. \textbf{e} Section of the instantaneous frequency trace obtained from the out-of-plane magnetisation, demonstrating a nonlinear modulation. \textbf{f} Normalised spectrum of the frequency modulation, exhibiting a comb-tooth separation similar to panel \textbf{a}.}
\label{fig:comb}
\end{figure}

{Based on the frequency and amplitude scans, we select a field magnitude of $B_\mathrm{{RF}}=5$~mT and a drive frequency of $f_\mathrm{d}=5$~GHz to further explore the dynamics. The average of the Fourier magnitudes from the out-of-plane magnetisation of each magnetic element is shown in Fig.~\ref{fig:comb}\textbf{a}. The spectrum clearly demonstrates} a frequency comb with a strong fundamental frequency response at 2.5~GHz, half the driving frequency, together with sidebands around several higher harmonics. The fundamental at half-frequency is consistent with parametric pumping~\cite{Lvov1994,Gurevich1996,Heinz2022}, as further discussed in the next section. The comb-tooth spacing {is determined to be} $321\pm2.58$~MHz with an approach specified in the Methods, a scale much smaller than either the drive frequency or the 2.5~GHz fundamental. {Such sub-GHz frequencies typically belong to localised modes that are under the ferromagnetic resonance spectrum. Computing the mode volume (specified in the Methods) reveals that this frequency is found in the vertex modifiers, shown in Fig.~\ref{fig:comb}\textbf{b}. The mode is consistent with a whispering gallery mode that is distorted by the diagonal bias field imparted from the ASI's remanent magnetisation state.} This whispering gallery mode is strongly coupled to the ASI, seen by the overlapping mode volume of the fundamental at $2.5$~GHz, shown in Fig.~\ref{fig:comb}\textbf{c}.

To further understand the origin of the frequency comb, we analyse the amplitude modulation (AM) and instantaneous frequency of the average out-of-plane magnetisation component. The analysis is detailed in the Methods. The time trace for the amplitude is shown in Fig.~\ref{fig:comb}\textbf{c}, exhibiting a clear nonlinear modulation that is highlighted as a red curve. The period of the AM signal is $\approx3.1$~ns, which is precisely the comb-tooth spacing. Moreover, the modulation is nonlinear, which is necessary to obtain spectral mixing. The spectrum of the AM signal is shown in Fig.~\ref{fig:comb}\textbf{d}, demonstrating a fundamental peak at 321~MHz and higher harmonics that encode the nonlinear profile. The time trace of the instantaneous frequency is shown in Fig.~\ref{fig:comb}\textbf{e}. Its frequency is clearly modulated by a nonlinear signal, where the spectrum of the frequency modulation is shown in Fig.~\ref{fig:comb}\textbf{f}, exhibiting a similar comb-like structure as in Fig.~\ref{fig:comb}\textbf{a}. This is not surprising since the frequency, and therefore phase, is closely related to the magnetisation dynamics. This analysis demonstrates that the proposed artificial spin ice structure is indeed dynamically coupled and that the external drive results in intrinsic nonlinear dynamics that produce the frequency comb via a nonlinear amplitude modulation.

\section*{Manipulation of the Frequency Comb}
\label{sec:origin}

{Having established a frequency comb in the raised vertex-modified ASI and its origin in the whispering gallery mode, we now investigate how the frequency comb can be manipulated. We first examine the effect of the incident angle ($\theta_i$)} between the drive and the ASI, see Eq.~\eqref{eq:angle}, with the drive frequency and amplitude fixed at 5~GHz and 5~mT. 
Simulations at each angle are initialised in the same remanent state. Rotating the field changes its longitudinal and transverse projections onto the nanomagnets, altering how the coupled modes are excited. We investigate a range of angles between $0$ and $\pi$ because of the two-fold symmetry of the ASI's remanent state~\cite{Iacocca2017c}.

\begin{figure}[t]
\centering
\includegraphics[width=5.8in]{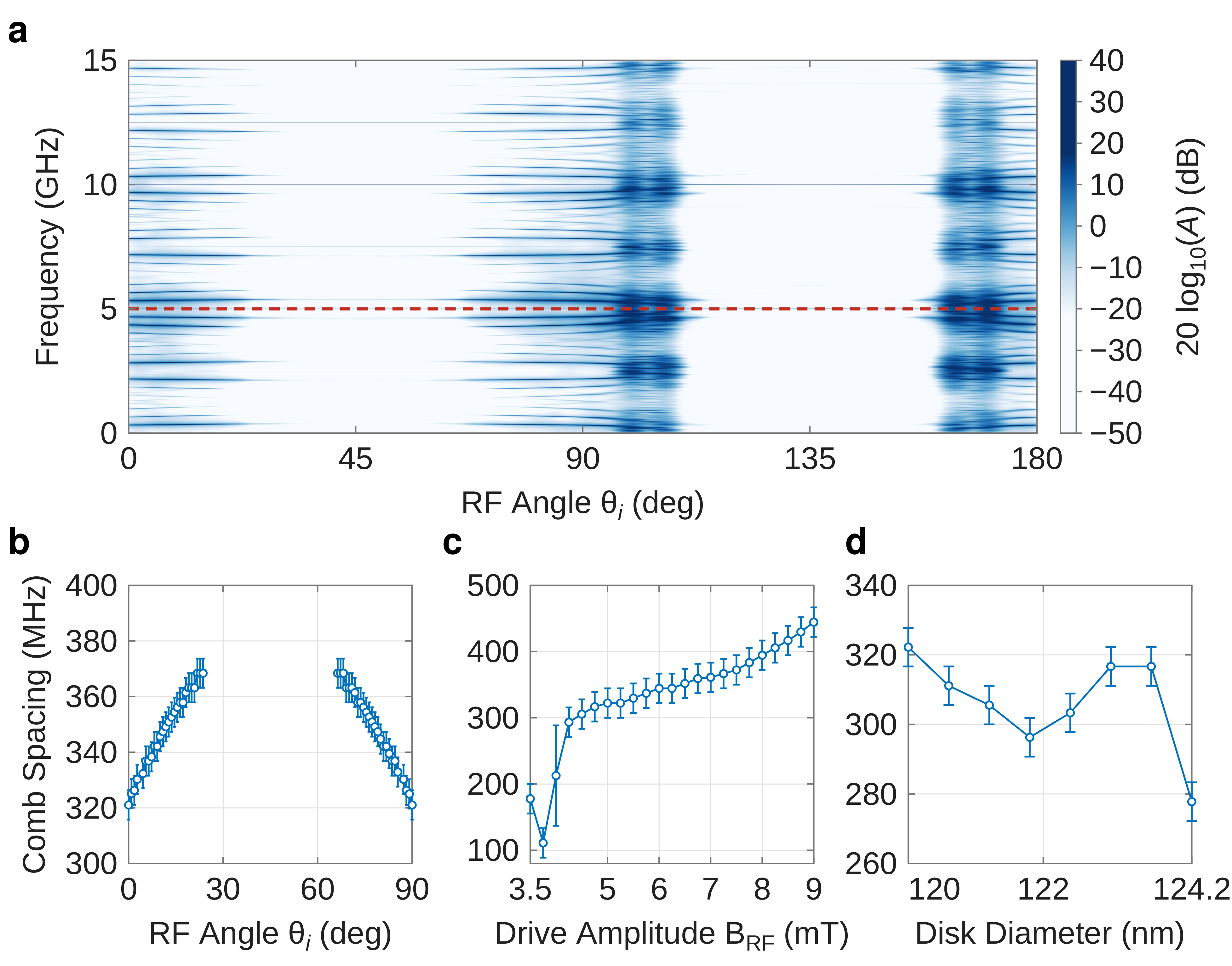}
\caption{\textbf{Manipulation of Frequency Comb} \textbf{a} Incident angle dependence of the frequency comb spectra. The two-fold symmetry of the remanent state is apparent, when the comb excited in the region where parametric pumping is favoured. Comb spacing as a function of \textbf{b} incident angle, \textbf{c} drive amplitude, and \textbf{d} modifier's diameter.}
\label{fig:origin}
\end{figure}

The spectra as a function of angle $\theta_i$ are shown in Fig.~\ref{fig:origin}\textbf{a}. Their symmetry is immediately apparent. The frequency comb is predominantly excited in the 0-20~deg and 65-90~deg ranges. In the vicinity of 45~deg, dynamics are only observed at the excited drive frequency. Past 90~deg, the frequency comb is only excited for a reduced range of angles, up to 95~deg. A broad and incoherent spectrum is visible between 95-110~deg and 160-175~deg while the comb is completely suppressed otherwise. We interpret these results based on the orientation of the remanent state. Parametric pumping is more efficient when the drive is along the remanent bias field, which is applicable between 0 and 90~deg. However, the excitation tends to be perpendicular to the remanent bias field between 90~deg and 180~deg, resulting in an efficient excitation of the drive frequency. Therefore, parametric pumping is arrested along with the nonlinear dynamics and coupling to the modifiers. We conclude that the frequency comb is excited when at least one of the sublattices, vertical or horizontal, is parametrically pumped.

We now investigate the manipulation of the comb teeth spacing. We first consider an active manipulation, i.e., due to the drive field angle of incidence and amplitude. In Fig.~\ref{fig:origin}\textbf{b}, we show the comb spacing as a function of angle of incidence. The extraction of the spacing from the spectra is discussed in the Methods. We see that the spacing increases approximately linearly as the angle of incidence approaches 45~deg with a tuneability of $\approx2$~MHz/deg. The drive's amplitude also leads to a tuneable comb spacing, as shown in Fig.~\ref{fig:origin}\textbf{c}. In this case, the tuneability is nonlinear, exhibiting a rapid increase above threshold followed by a smooth increase. In this case, the comb spacing spans 300~MHz, with the comb being tuneable at an approximate rate of $25$~MHz/mA.

Now considering passive manipulation, the comb originates from the whispering gallery mode, implying that the comb spacing must depend on the geometry and magnetic properties of the vertex modifier. To substantiate this statement, we investigate the dependence of the comb spacing on the modifiers' diameter in Fig.~\ref{fig:origin}\textbf{d}. Under the selected disc diameter, no frequency comb was obtained. For larger diameters we see that the comb spacing first decreases to $295$~MHz and then increases to the $300$~MHz range. It is noteworthy that this variation occurs in the span of a few nanometres, suggesting that fabrication variations will affect the purity of the frequency comb. Indeed, at more than 124~nm, we see a drastic reduction in the comb spacing. However, the variation is in a range of $30$~MHz, which is likely small enough to allow for a coherent frequency comb. 
We expect that further control can be achieved by varying the thickness of the modifiers or using other materials for the modifier, e.g., CoFe, which could provide even stronger coupling due to its larger saturation magnetisation.

\section*{Conclusion}

We numerically demonstrated that a raised vertex-modified square ASI geometry enhances the dynamic coupling between magnetic elements, providing a route for nonlinear coupling. Nonlinear effects are demonstrated by a self-induced Floquet frequency comb in which parametric pumping couples to a whispering gallery mode that determines the comb teeth and results in nonlinear amplitude modulation. These results demonstrate that raised vertex-modified ASIs can be engineered as nanoscale microwave devices, capable of generating tuneable magnonic frequency combs from a single microwave drive. Applications as a microwave device include the use of these ASIs as frequency generators, multi-tone sources for frequency conversion and mixing, and as a probe source for circuit characterisation and multiplexed resonator readouts. In one possible application, inductive coupling to an on-chip transmission line can enable electrical detection of the frequency comb, where various comb-tooth frequencies could be band-pass filtered and fed-back through a microwave circuit, providing frequency-selective feedback without requiring an independent external secondary generated frequency driver that would also require additional complex circuitry.

Several open questions remain. First and foremost is the likelihood of observing such a frequency comb experimentally. Two important facts must be considered. First, the variability of elements will affect the purity of the frequency comb. This can result in wider peaks or challenges in maintaining coherent dynamics. Second, the fabrication requires a small gap between the ASI and the disc modifiers, as well as alignment between the modifiers and the vertex, which can be difficult to realise. However, further design optimisations can be made to minimise the impact of fabrication imperfections. For example, larger elements or harder magnets could be used to both improve the alignment and increase the coupling.

In summary, our work demonstrates that partial overlap between magnetic elements is a promising avenue to reconfigurable functional magnetic devices. In the case of the raised vertex-modified square ASI, the modifiers can be engineered in size, material, and shape to achieve desired functionalities. Similarly, the underlying ASI can be modified in terms of materials, geometry, and aspect ratio of the composing nanomagnets. This type of geometry also suggests reconfigurable or tuneable waveguide properties, which would resolve the long-standing issue of limited information transport in ASIs.

\section*{Methods}

\subsection*{Micromagnetic Model}

The simulations use MuMax3~\cite{Vansteenkiste2014}, {a GPU-accelerated package that solves the} the Landau--Lifshitz--Gilbert equation
\begin{equation}
\frac{\partial\mathbf{m}}{\partial t}=-\frac{\gamma}{1+\alpha^2}\left[\mathbf{m}\times\mathbf{B}_{\mathrm{eff}}+\alpha\mathbf{m}\times(\mathbf{m}\times\mathbf{B}_{\mathrm{eff}})\right],
\label{eq:llg}
\end{equation}
where $\gamma$ is the positive gyromagnetic-ratio magnitude in rad~s$^{-1}$~T$^{-1}$ {and $\mathbf{m}=\mathbf{M}/M_s$ is the magnetisation vector normalised to the saturation magnetisation $M_s$}. The effective field {in our simulations} includes exchange, {dipole,} and applied-field contributions. Both magnetic layers use {material parameters of permalloy:} $M_s=790$~kA~m$^{-1}$, $A_{\mathrm{ex}}=10$~pJ~m$^{-1}$ and $\alpha=0.01$. Crystalline anisotropy {can be neglected for permalloy} and thermal fluctuations are not included.

The $520\times520\times25$~nm$^3$ domain is discretised into $256\times256\times5$ cells of $2.03125\times2.03125\times5$~nm$^3$. In the $D=120$~nm reference driven geometry, a 5~nm nonmagnetic spacer separates the lower layer of 10~nm-thick nanomagnets from the upper layer of 10~nm-thick cylindrical modifiers. The voids are also nonmagnetic. We use periodic in-plane boundaries with ten demagnetising-field replicas per side and no periodicity along $\hat{\mathbf{z}}$. We integrate the driven dynamics using the adaptive Dormand--Prince RK45 solver with a maximum time step of 1~ps and a nominal output interval of 20~ps.

\subsection*{State Preparation and Drive Sweeps}

We initialise the horizontal and vertical islands along $+\hat{\mathbf x}$ and $+\hat{\mathbf y}$, respectively, and the modifiers along $(\hat{\mathbf x}+\hat{\mathbf y})/\sqrt{2}$. MuMax3's \texttt{relax()} disables precession to prepare a zero-field remanent state. The 120~nm diameter reference trace and angle runs use a 10~ns zero-field hold before applying the RF-drive.

For the frequency sweep simulation in Fig.~\ref{fig:geometry}\textbf{b}, we apply the RF-drive along $\hat{\mathbf{x}}$. We increase the drive frequency from 1 to 15~GHz in 50~MHz steps at 5~mT, carrying the final magnetisation into the next step. For the amplitude sweep in Fig.~\ref{fig:geometry}\textbf{c}, the drive is fixed at 5~GHz and the plotted amplitudes run from 1.00 to 15~mT in 0.25~mT steps. Each spectrum uses the final 2,250 samples of a 2,750-sample record at nominal 20~ps intervals, giving a 45~ns analysis window and 22.22~MHz FFT bin spacing.

For the angle sweeps, we utilise the same 5~GHz and 5~mT RF-drive and sample 199 uniformly spaced in-plane field angles $\theta_i\in[0,\pi]$ measured from the positive $\hat{\mathbf{x}}$ axis [Eq.~\eqref{eq:angle}]. At each angle, we repeat the zero-field preparation, apply the drive for 10~ns, and record for 200~ns with the drive on. We omit the first 10~ns of each recording for Fig.~\ref{fig:origin}\textbf{a,b}, leaving 9,500 samples and a bin spacing of 5.26~MHz. Panel~\textbf{a} shows the full angular sweep and panel~\textbf{b} shows resolved comb-teeth spacings over $0$--$90^\circ$. For panel~\textbf{d}, the drive remains along $\hat{\mathbf{x}}$ at 5~GHz and 5~mT. The eight plotted modifier diameters run from 120.0 to 124.2~nm in 0.6~nm steps. We omit the first 20~ns of each 200~ns diameter recording, giving 5.56~MHz bin spacing.

\subsection*{Magnetisation Spectrum}

After the zero-field hold, we apply the 5~GHz and 5~mT RF-drive along $\hat{x}$ for 10~ns before recording 200~ns of driven dynamics at nominal 20~ps intervals. For each of the $M=21$ magnetic elements, we subtract the time mean from its out-of-plane magnetisation $m_{z}(t)$ and compute the unscaled FFT $X_r(k)$ of all $N$ samples without resampling, tapering, or zero paddling. We display the frequency spectrum as the mean of the FFT magnitudes obtained for each of the $M$ nanomagnets expressed in decibels (dB) relative to unity, 
\begin{equation}
S(k)=20\log_{10}\!\left(\frac{1}{MN}\sum_{r=1}^{M}|X_r(k)|\right),
\qquad f_k=\frac{k}{Nh}.
\end{equation}
Here, $h$ is the mean saved interval and the FFT resolution is 5~MHz. We plot the non-negative-frequency bins throughout 20~GHz without doubling their amplitudes. 

\subsection*{Quantification of Comb Teeth}

An ideal frequency comb has equally spaced spectral peaks at $f_n=f_0+n\Delta f$, where $\Delta f$ is the comb-tooth spacing. In our reference spectrum, we assign order $n=0$ to the fundamental frequency at $f_0=f_{\mathrm d}/2$ and label sidebands pairs $n=\pm1,\pm2,\pm3,\ldots$ in order of increasing or decreasing distance from $f_0$.

To quantify the comb spacing, we examine a range of frequencies around the direct and parametrically pumped frequencies. In each range, up to 5 sidebands are identified with a peak-finding routine native to MATLAB, \texttt{findpeaks}. The obtained peaks are shifted to the location of the fundamental peak, and outliers are removed from the series. The comb spacing is then determined as the mean of all the identified peaks and the error is given by their standard deviation. When the comb spacing is identified, the standard deviation is typically on the order of numerical accuracy. For this reason, we report the frequency resolution as error, unless the standard deviation of the sideband's location is larger.

\subsection*{Amplitude and Frequency Modulation}

For the amplitude modulation, we average the $M$ individual $m_z(t)$ traces with equal weight to obtain $\bar m_z(t)$. For each trace, we extract the upper envelope using MATLAB's \texttt{envelope} function in \texttt{peak} mode with the same minimum separation. We retain the trace from 5~ns onward, subtract their mean, take the un-windowed FFT, and divide its magnitude by its peak before averaging the $M$ individual spectra.

For the instantaneous frequency, we resample $\bar m_z(t)$ on a uniform grid using \texttt{pchip}, subtract its time mean, and unwrap the phase $\phi$ of its Hilbert analytic signal. The instantaneous frequency is the phase rate $f_{\mathrm{inst}}=(2\pi)^{-1}d\phi/dt$, evaluated using a centred five-point derivative. The spectrum of the instantaneous frequency is obtained by subtracting the main, take the un-windowed FFT, and normalise its absolute magnitude.

\subsection*{Spatial Profiles and Mode Interpretation}

To obtain the mode profiles, we Fourier transform the out-of-plane magnetisation $m_z(t)$ at each magnetic cell and denote the Fourier coefficient in frequency bin $k$ by $\hat{m}_z(k)$. We extract the power $P=|\hat{m}_z(k)|^2$ as a function of frequency and plot $\log_{10}(P/P_{\max})$, where $P_{\max}$ is the peak power in each map.

\section*{Data Availability}
The authors declare that the data supporting the findings of this study as well as MuMax3 input files are available at OSF (\href{https://osf.io/buqhp/overview}{https://osf.io/buqhp/overview})

\section*{Acknowledgements}
The authors acknowledge M. B. Jungfleisch for fruitful discussions. This material is based upon work supported by the National Science Foundation under Grant No. 2532497.

\section*{Author Contributions}
N.R. performed the numerical work, ran the micromagnetic simulations, and analysed the results. E.I. conceived the project and produced several analysis routines. Both authors carried out validation simulations, analysed the data, and wrote the paper.

\section*{Competing Interests}
The authors declare no competing interests.

\section*{Correspondence}
Correspondence should be addressed to E. Iacocca at \href{mailto:eiacocca@uccs.edu}{eiacocca@uccs.edu}.



%

\onecolumngrid
\clearpage

\textbf{\large{Supplementary Material: Self-Induced Tunable Microwave Floquet Frequency Comb in a Raised Vertex-Modified Artificial Spin Ice}}
\\

N. Rentzber and E. Iacocca
\newpage

\setcounter{section}{0}
\renewcommand{\thesection}{SI \arabic{section}}

\setcounter{figure}{0}
\renewcommand{\thefigure}{SI \arabic{figure}}

\setcounter{table}{0}
\renewcommand{\thetable}{SI \Roman{table}}

\setcounter{equation}{0}
\renewcommand{\theequation}{SI \arabic{equation}}

\section{Static Coupling}
\label{SI1}

\begin{figure}[!htbp]
\centering
\includegraphics[width=5.8in]{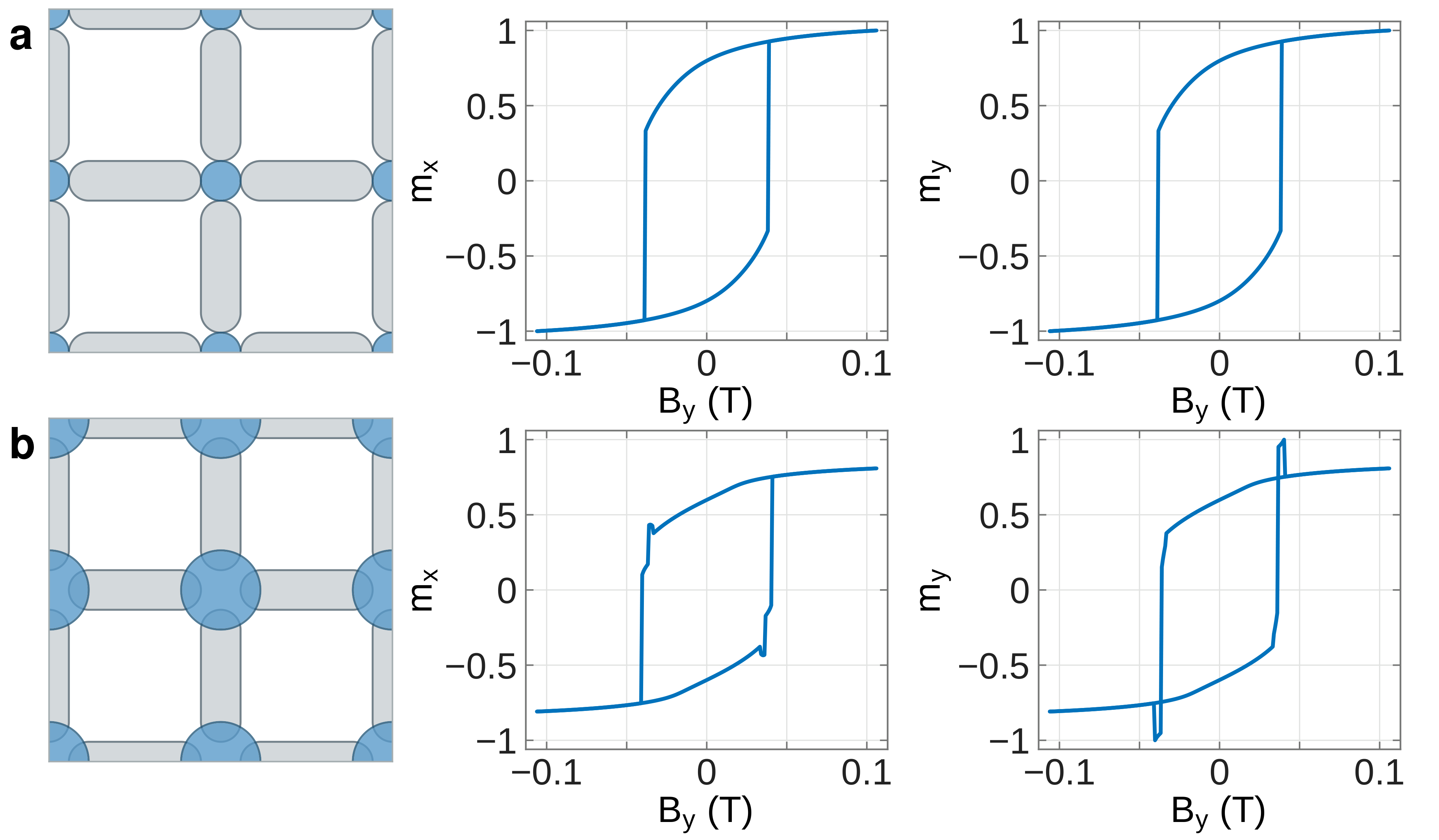}
\caption{\textbf{Effect of Modifier Size on Magnetisation.}
\textbf{a} $D=60$~nm.
\textbf{b} $D=120$~nm.
The hysteresis loops depict the $m_x$ and $m_y$ components versus the field component $B_y$.}
\label{SI:fig1}
\end{figure}

\begingroup
Provided are two examples, one with a modifier diameter of $D=60$~nm, displaying no physical overlap between the modifier and the nanomagnets. The other being our $D=120$~nm reference geometry, which has a 30~nm overlap with the nanomagnets. Fig.~\ref{SI:fig1} depicts the hysteresis loops for both scenarios. In the simulation, we relax at $B=+150$~mT and sweep to $-150$~mT and back in 1~mT steps along the in-plane diagonal. In MuMax3, we minimise the energy at each step from the preceding state (\texttt{MinimizerStop=1e-6}). The field components $B_x=B_y=B/\sqrt{2}$ reach $\pm106$~mT.

For the $D=60$~nm modifier, we observe an ideal Stoner--Wohlfarth hysteresis loop with a single sharp reversal on each branch. However, using our reference design ($D=120$~nm) where the modifier overlaps with the nanomagnets, both in-plane magnetisation components develop notches (Fig.~\ref{SI:fig1}\textbf{a,b}) near reversal from an instantaneous switching event along the horizontal nanomagnets. We interpret these switching events as evidence for static coupling between the cylindrical vertex modifiers and the nanomagnets.\par
\endgroup

\FloatBarrier

\section{Dynamic Coupling}
\label{SI2}

The hysteresis loops in Sec.~\ref{SI1} probe static coupling during magnetisation reversal. To examine the dynamic response of the $D=120$~nm geometry, we simulate zero-field ferromagnetic resonance (FMR). After relaxing the magnetisation and holding it at zero applied field for $5$~ns, we apply a $10$~mT pulse along the $+\hat{\mathbf{z}}$ for $10$~ps. We then remove the field and record the free precession for $20$~ns at nominal $10$~ps intervals. 

\begin{figure}[!htbp]
\centering
\makebox[\linewidth][c]{\includegraphics[width=6.7in]{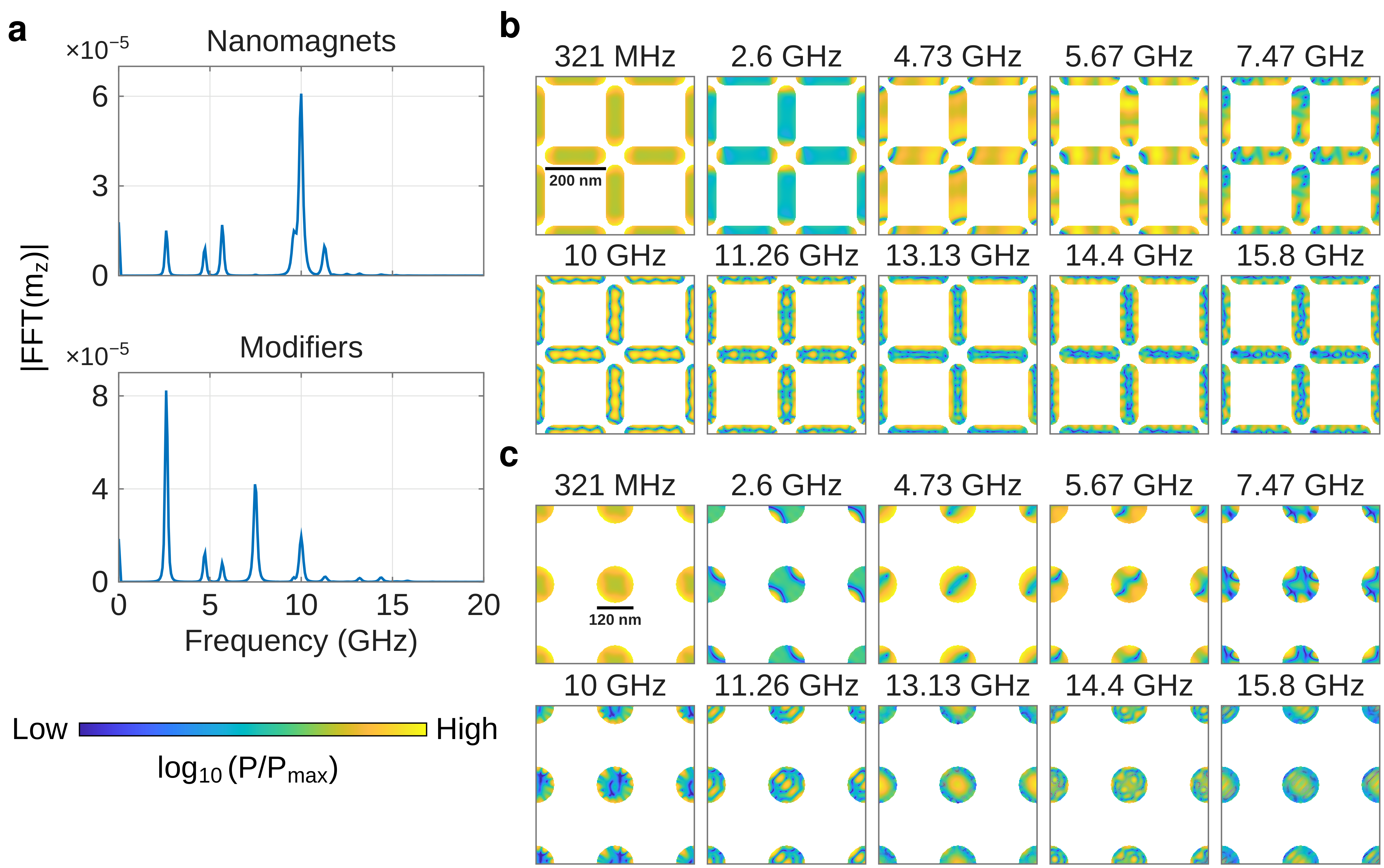}}
\caption{\textbf{Magnetisation Spectra and Spatial Mode Profiles.} \textbf{a} Fourier magnitude of the out-of-plane magnetisation $m_z(t)$ in the nanomagnets (upper trace) and cylindrical vertex modifiers (lower trace). \textbf{b,c} Spatial maps of the Fourier power $P=|\hat{m}_z(k)|^2$ in the nanomagnets (\textbf{b}) and modifiers (\textbf{c}).}
\label{SI:figFMR}
\end{figure}

Figure~\ref{SI:figFMR}\textbf{a} compares the Fourier spectra of the out-of-plane magnetisation $m_z(t)$ in the nanomagnets and the cylindrical vertex modifiers during free precession. To examine how each layer participates at a given frequency, we compare the spatial distribution of the Fourier power in the nanomagnets and modifiers at the same frequencies (Fig.~\ref{SI:figFMR}\textbf{b,c}).

\FloatBarrier

\end{document}